\documentclass[a4paper,fleqn]{cas-dc}

\usepackage[numbers,sort&compress]{natbib}
\usepackage{amsmath,amssymb,amsfonts}
\usepackage{xfrac} 
\usepackage{mathtools}
\usepackage{algorithmic}
\usepackage{tikz}
\usetikzlibrary{arrows.meta,calc,fit,positioning}
\usepackage{textcomp}
\usepackage{eurosym}
\usepackage{booktabs}
\usepackage{url}
\usepackage[acronym,nomain]{glossaries}
\glsdisablehyper

\ExplSyntaxOn
\bool_gset_true:N \g_stm_nologo_bool
\ExplSyntaxOff

\newacronym{vpp}{VPP}{Virtual Power Plant}
\newacronym{icnn}{ICNN}{Input Convex Neural Network}
\newacronym{lp}{LP}{Linear Program}
\newacronym{dr}{DR}{Demand Response}
\newacronym{rl}{RL}{Reinforcement Learning}
\newacronym{rmab}{RMAB}{Restless Multi-Armed Bandit}
\newacronym{tcl}{TCL}{Thermostatically Controlled Load}
\newacronym{ev}{EV}{Electric Vehicle}
\newacronym{pi}{PI}{Proportional-Integral}
\newacronym{mdp}{MDP}{Markov Decision Process}
\newacronym{rmse}{RMSE}{Root Mean Square Error}
\newacronym{kpi}{KPI}{Key Performance Indicator}
\newacronym{cop}{COP}{Coefficient of Performance}
\newacronym{soc}{SoC}{State of Charge}
\newacronym{gru}{GRU}{Gated Recurrent Unit}
\newacronym{mlp}{MLP}{Multilayer Perceptron}
\newacronym{fedavg}{FedAvg}{Federated Averaging}
\newacronym{fedadam}{FedAdam}{Federated Adam}
\newacronym{brp}{BRP}{Balance Responsible Party}

\newcommand{\R}{\mathbb{R}}
\newcommand{\E}{\mathbb{E}}
\newcommand{\state}{x}            
\newcommand{\action}{u}           
\newcommand{\price}{\lambda}      
\newcommand{\windex}{\lambda^{\star}} 
\newcommand{\retail}{\lambda^{\mathrm{r}}} 
\newcommand{\Nh}{N}               
\newcommand{\pstar}{\hat{P}}      

\begin{document}
\let\WriteBookmarks\relax
\def\floatpagepagefraction{1}
\def\textpagefraction{.001}

\shorttitle{A Residential Heat-Pump Virtual Power Plant for Wholesale Markets}
\shortauthors{Peirelinck et~al.}

\title[mode = title]{A Residential Heat-Pump Virtual Power Plant: Scalable Flexibility Aggregation and Dispatch for Wholesale Markets}
\tnotemark[1]
\tnotetext[1]{This research was funded by the CETPartnership, under the Joint Call 2023. The
CETPartnership's research projects are co-funded by the European Commission (Grant Agreement
No.~101069750) and the national funding organizations listed on the CETPartnership website,
Project No.~CETP-2023-00493 (DigiRES) \url{https://www.digi-res.eu/}.}

\author[1]{Thijs Peirelinck}
\author[1]{Gargya Gokhale}
\author[1]{Jonas Van Gompel}
\author[1]{Muhammad Hafeez Saeed}[orcid=0000-0003-4688-6049]
\cormark[1]
\ead{muhammad.saeed@centrica.com}

\affiliation[1]{organization={Energised Futures --- Powered by Centrica},
            city={Antwerp},
            country={Belgium}}
\cortext[1]{Corresponding author}

\begin{abstract}
Power systems with a growing share of intermittent renewable generation need increasing amounts of
flexibility. Heat pumps create such a resource: the thermal inertia of buildings allows the heat pump's
consumption to be shifted in time without sacrificing comfort. This flexibility can be exploited 
on wholesale energy markets by actively
managing a fleet's day-ahead and imbalance market positions. 
Doing so is challenging, however: the aggregate flexibility of a heat-pump
fleet has no tractable exact description and
coordinating many homes in real time scales poorly with fleet size. This paper presents an
aggregation-and-dispatch method that addresses these challenges by pricing flexibility rather than modelling it.
Day-ahead, a model of the fleet's aggregate flexibility is learned directly from operating data and
used to commit a cost-optimal consumption plan. In real time, the plan is delivered by ranking
homes on a learned activation price for shifting their heating, and
switching on the cheapest homes first. In simulation on a 200-home fleet over three Belgian
winters, dispatch delivers the committed plan with an imbalance of about 11\% of the
committed energy. Combining day-ahead arbitrage with imbalance-market positions cuts total
procurement cost by 14\% to 37\%.
\end{abstract}


\maketitle

\glsresetall

\section{Introduction}
\label{sec:intro}
The growing share of intermittent renewable generation increases the power
system's need for demand flexibility: consumption that can move in time to
follow the varying supply. The electrification of residential heating creates
such a resource. Heat pumps are becoming a large, weather-driven load, and the
thermal mass of the buildings they heat allows their consumption to be shifted.

This paper takes the perspective of an energy supplier or aggregator, who is
naturally positioned to exploit this flexibility. A supplier already procures
its customers' energy on the wholesale market: day-ahead, it nominates the
consumption it expects, and, acting as its customers' \gls{brp}, it settles any
deviation between the nominated position and the metered consumption at the
imbalance price. Ordinarily, customer consumption is a given that the supplier
can only forecast. For a fleet of heat pumps the supplier can shift energy it 
must procure towards
the cheap hours and manage its imbalance position actively. Possibly, the
supplier then has to compensate households for any extra cost this steering
causes them. The fleet becomes a \gls{vpp}: a collection
of small, distributed resources coordinated to act on the electricity market as
a single, larger unit.

Operating the fleet this way couples two decisions on distinct timescales. 
Day-ahead, the aggregator must commit an
aggregate consumption plan against (forecast) day-ahead prices. Committing well requires
knowing what the fleet can jointly deliver: the set of aggregate power profiles
that keeps every home within its comfort band. This set has no tractable exact
description \cite{muller2019aggregation,wang2021aggregate,liu2022opf}, and the
individual thermal models needed to construct it are rarely available in
practice \cite{liu2019trajectory,gokhale2023realworld}. In real time, the
aggregator must deliver the committed plan by deciding, every quarter-hour,
which homes to heat. The homes are coupled only through the shared aggregate
day-ahead nomination. Yet, choosing their actions jointly means searching over $2^{\Nh}$
on/off combinations, which is intractable for large fleets.

A first body of work addresses the day-ahead nomination problem by characterising the
aggregate flexibility of \glspl{tcl}, so that the fleet can be
represented compactly for market participation. \Glspl{tcl} have been modelled
as a generalised (virtual) battery \cite{hao2015aggregate} and used to
arbitrage wholesale prices \cite{mathieu2015arbitraging}, and \gls{ev} fleets
have been aggregated to bid a day-ahead plan learned from operating data
\cite{vandael2015reinforcement}. More precise descriptions represent the
aggregate feasible set geometrically, with zonotopes \cite{muller2019aggregation},
operating envelopes \cite{liu2022opf}, or temporally coupled polytopes
\cite{wang2021aggregate,chen2020aggregate}. Constructing these sets, however,
requires device parameters that, for heat pumps, are uncertain or unavailable in
practice. Recent work therefore learns the aggregate model from data:
Lin \emph{et al.}~\cite{lin2025modelfree} train an \gls{icnn} surrogate, a
neural network constrained to be convex, so that it can be embedded in a
market-clearing problem as linear constraints without binary variables
\cite{chen2020voltage,amos2017icnn}. We adopt this learned convex-surrogate
principle and adapt it to the temporal flexibility of a heat-pump fleet: a
convex surrogate of how the fleet's stored heat responds to the power it
draws, identified from aggregate operating data alone.

A second body of work addresses the real-time dispatch challenge. \Gls{rl} has proved
effective at controlling individual \glspl{tcl} such as electric water heaters and heat
pumps without a building model \cite{ruelens2018theory,peirelinck2021domain}.
Fleet-scale approaches organise the problem hierarchically: an aggregate
layer decides how much power the fleet should consume, and a dispatch layer
decides which devices deliver it \cite{liu2019trajectory,gokhale2023realworld}.
Within this architecture, the state of the art ranks devices by learned value
estimates. Liu \emph{et al.}~\cite{liu2019trajectory} rank domestic hot-water
heaters by the estimated cost of deviating from their baseline policy, in a
commercial trajectory-tracking deployment. Gokhale
\emph{et al.}~\cite{gokhale2023realworld} apply the same principle in a
real-world pilot: an \gls{rl}-based ranker estimates the value of
deviating from business-as-usual heating, and a \gls{pi} dispatcher selects
households accordingly. These deployments establish that learned value
differences coordinate a fleet effectively. The advantage they rank on
estimates the cost of a deviation: the extra energy consumed when a home
departs from its baseline policy. It does not 
state the per-unit payment at which activating the home becomes worthwhile. 
As a result, it cannot be compared directly against
the prices the aggregator faces. 

Restless-bandit theory provides exactly such a price.
For a collection of systems that evolve whether or not they are actuated, and
that are coupled only through a shared budget, the Whittle index
\cite{whittle1988restless} assigns each system a break-even activation price:
the payment at which the system is indifferent between acting now and waiting.
Activating the systems with the lowest index first is asymptotically optimal
under mild conditions \cite{weber1990index}. In energy systems, this
perspective has been applied to large-scale \gls{ev} charging \cite{yu2015large}.
However, in the considered problem, no dynamic model is available for the individual homes, 
so the index cannot be computed analytically.
Recent work in other domains learns Whittle indices directly from data
\cite{nakhleh2021neurwin,avrachenkov2022whittle}. To our knowledge, it has not
been used to dispatch a heat-pump fleet against a market commitment. We learn
the index model-free and use it as each home's bid in a merit-order dispatch.

The proposed method combines the aggregate-flexibility surrogate with
the per-home Whittle index. Each day, the
day-ahead layer solves a single \gls{lp} over the \gls{icnn} surrogate and
commits the cost-optimal aggregate plan $\pstar$. In real time (every
quarter-hour), the dispatch layer ranks the homes by their index (activation price) and activates
the cheapest ones until the fleet delivers $\pstar$. Sorted, the indices form
a supply curve of the fleet's flexibility, with the committed
plan setting how deep this merit order clears.

The same price ranking lets the aggregator manage its imbalance position
deliberately. When the imbalance price makes a deviation from the plan
worthwhile, re-clearing the merit order at the adjusted price steers the fleet
away from $\pstar$ at a known opportunity cost. Likewise, the day-ahead
nomination itself can be positioned relative to the planned consumption when
the forecast spread between the imbalance and day-ahead prices justifies the
risk. Both positions settle at the imbalance price and add revenue on top of
the day-ahead saving. Finally, because each home's index depends only on its
own state and transitions, the index can be trained in a federated manner:
homes share model updates rather than raw consumption data.

In sum, the contribution of this paper is an integrated and scalable aggregation-and-dispatch
method for residential heat-pump \glspl{vpp}, learned entirely from operating
data. The fleet's day-ahead position is committed through an \gls{lp} and delivered in
real time through a merit order on activation price, which extends naturally to
opportunity-cost-aware imbalance positioning. We
demonstrate the method on a fleet of 200 (simulated) heat pumps over three Belgian winters,
evaluated against a passive fleet in which every home holds the floor of its
comfort band without any coordination.

The remainder of the paper is organised as follows. Section~\ref{sec:problem}
formulates the heat-pump \gls{vpp} control problem. Section~\ref{sec:dayahead} develops the \gls{icnn} aggregate-flexibility
model and the day-ahead procurement \gls{lp} that sets the aggregate plan.
Section~\ref{sec:whittle}
derives the Whittle-index dispatch policy.
Section~\ref{sec:results} presents the simulation study and compares
centralised and federated training. Section~\ref{sec:conclusion} concludes the
paper.

\section{Problem Formulation}
\label{sec:problem}
A fleet of $\Nh$ residential heat pumps is aggregated into a single \gls{vpp} that
procures the fleet's electricity on the wholesale day-ahead market and delivers it to
the homes in real time. The objective is to minimise the fleet's total
procurement cost. This cost is shaped by decisions on two
timescales~\cite{liu2019trajectory,gokhale2023realworld}: day-ahead, an aggregate
consumption plan $\pstar$ is committed for the fleet. In
real time, $\pstar$ must be delivered by deciding, at each $\Delta t=15$\,min
control step $t$, which homes to heat. $\pstar$ couples the homes' decisions. 
The fleet is indexed by $i\in\mathcal{N}=\{1,\dots,\Nh\}$; home $i$ draws power $P_{i,t}$,
so the fleet aggregate is $\sum_{i\in\mathcal{N}}P_{i,t}$. One home is modelled as a
thermal arm and the coupled fleet as a \gls{rmab}.

\subsection{Virtual Power Plant Operation}
\label{sec:aggregator-problem}
\begin{figure}[pos=t]
\centering
\begin{tikzpicture}[
  font=\sffamily\footnotesize,
  >=Stealth,
  hdr/.style={draw=black, line width=0.6pt, fill=black!18, minimum width=\columnwidth,
    minimum height=0.46cm, align=center, font=\sffamily\footnotesize\bfseries},
  stg/.style={draw=black, dashed, line width=0.4pt, fill=white,
    minimum width=\dimexpr\columnwidth-1.2cm\relax,
    minimum height=0.46cm, align=center, font=\sffamily\footnotesize},
  bdy/.style={draw=black, line width=0.6pt, fill=none, inner xsep=0.6cm, inner ysep=0.26cm},
  arr/.style={-{Stealth[length=1.8mm]}, line width=0.5pt},
  lab/.style={font=\sffamily\footnotesize}
]
\node[stg] (icnn) {learn aggregate flexibility (ICNN)};
\node[stg, below=0.28cm of icnn] (lp) {day-ahead procurement LP};
\draw[arr] (icnn) -- (lp);
\node[bdy, fit=(icnn)(lp)] (dabody) {};
\node[hdr, anchor=south] at (dabody.north) {Day-ahead aggregator};

\node[stg, below=1.5cm of lp] (rank) {rank homes by $\lambda^{\star}$};
\node[bdy, fit=(rank)] (rtbody) {};
\node[hdr, anchor=south] at (rtbody.north) (rthdr) {Real-time dispatcher};
\draw[arr] (dabody.south) -- node[right, lab] {$\pstar_t$} (rthdr.north);

\coordinate (bus) at ($(rtbody.south)+(0,-0.45cm)$);
\draw[line width=0.5pt] (rtbody.south) -- (bus);
\draw[line width=0.5pt] ($(bus)+(-2.6cm,0)$) -- ($(bus)+(2.6cm,0)$);
\node[lab, right] at ($(rtbody.south)!0.5!(bus)$) {$u^{\star}_i$};
\node[fill=white, inner sep=2pt] at ($(bus)+(1.15cm,0)$) {$\cdots$};
\foreach \x/\f/\n in {-2.6/0.38/a, -1.4/0.20/b, -0.2/0.42/c, 2.6/0.15/d} {
  \coordinate (B\n) at ($(bus)+(\x cm-0.28cm,-1.35cm)$);
  \fill[black!25] ($(B\n)+(0.04cm,0.04cm)$) rectangle ($(B\n)+(0.52cm,\f cm)$);
  \draw[line width=0.5pt] (B\n) rectangle ($(B\n)+(0.56cm,0.56cm)$);
  \draw[line width=0.5pt, fill=white] ($(B\n)+(-0.06cm,0.56cm)$) -- ($(B\n)+(0.28cm,0.84cm)$) -- ($(B\n)+(0.62cm,0.56cm)$) -- cycle;
  \draw[arr] ($(bus)+(\x cm,0)$) -- ($(B\n)+(0.28cm,0.84cm)$);
}
\end{tikzpicture}%
\caption{Two-layer aggregator architecture. 
The day-ahead layer learns a convex surrogate of the fleet's aggregate flexibility and solves a procurement \gls{lp} 
for the committed plan $\pstar$; 
the real-time layer tracks $\pstar$ by ranking household activations $u^{\star}_i$ with a 
Whittle-index merit-order policy.}
\label{fig:two-layer-architecture}
\end{figure}
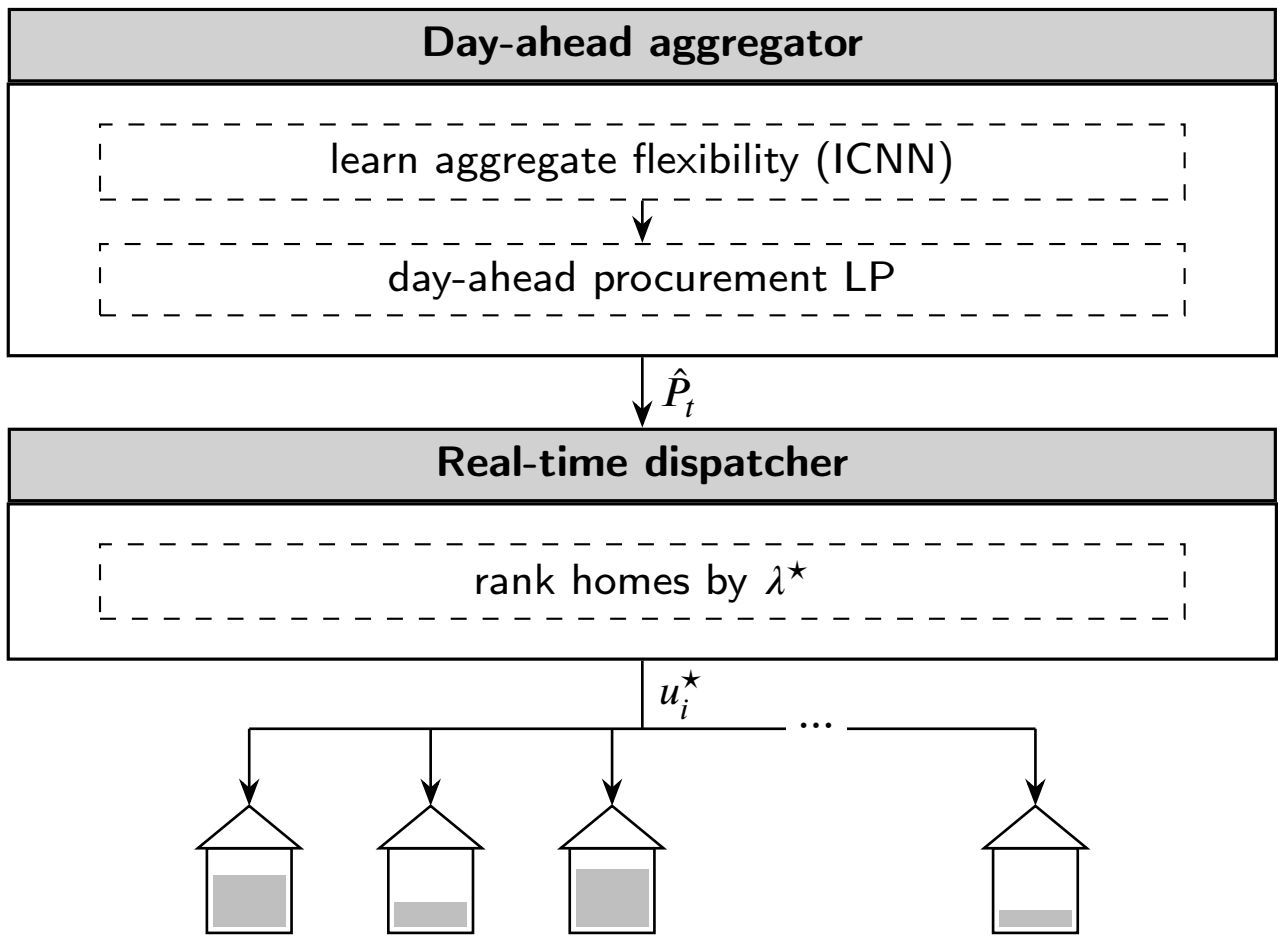

Formally, over the day-ahead horizon $\mathcal{T}$ the aggregator chooses an
aggregate plan $\pstar$, a day-ahead financial position $b$, and a real-time
dispatch policy $\mu$ that maps household states to setpoint actions. The full problem is
\begin{equation}
\begin{aligned}
\min_{\pstar,b,\mu}\quad
&\sum_{t}\lambda^{\mathrm{DA}}_t P^{\mathrm{nom}}_t\Delta t \\
&+\,\textstyle\sum_{t}\pi_t\big(\sum_{i}P_{i,t}-P^{\mathrm{nom}}_t\big)\Delta t \\
&+\,\widehat C^{R_C}(\pstar,\mu) \\
\text{s.t.}\quad
&\text{household thermal dynamics and comfort},\\
&\pstar\in\mathcal{F}^{\mathrm{DA}},\\
&P^{\mathrm{nom}}_t=\pstar_t+b_t,\\
&\action_{i,t}=\mu_i(\mathbf{x}_t),\\
&i\in\mathcal{N},\\ 
&t\in\mathcal{T},
\end{aligned}
\label{eq:aggregator-problem}
\end{equation}
where $\lambda^{\mathrm{DA}}_t$ is the wholesale day-ahead price, $\pi_t$ the imbalance
price, $\widehat C^{R_C}$ the expected household-compensation cost, and
$\mathcal{F}^{\mathrm{DA}}$ the aggregate day-ahead flexibility set.
The day-ahead decisions $\pstar$ and $b$ are taken
against forecasts of $\lambda^{\mathrm{DA}}$ and $\pi$. The
nomination offsets the physical plan $\pstar$ by a hedge position $b_t$:
when the forecast imbalance price differs from the day-ahead price, shifting
the nomination trades energy bought at $\lambda^{\mathrm{DA}}_t$ against a
deviation settled at $\pi_t$. Likewise, in real time, the metered consumption
$P^{\mathrm{met}}_t=\sum_i P_{i,t}$ can be steered to a target
$P^{\mathrm{eff}}_t$ that deviates from $\pstar_t$ when the imbalance price
makes the deviation worthwhile (implicit balancing).
Solving \eqref{eq:aggregator-problem} directly would require a
tractable description of $\mathcal{F}^{\mathrm{DA}}$ and a joint real-time
controller over $2^{\Nh}$ household actions. We therefore decompose it into the
two layers shown in Fig.~\ref{fig:two-layer-architecture}. The day-ahead layer learns 
a model predicting the fleet's mean state of charge as
a function of the commanded aggregate power profile, over which a procurement
\gls{lp} commits the plan $\pstar$. The real-time
layer then delivers $\pstar$ by ranking and activating households by their
Whittle index.

\subsection{A Single Heat Pump as a Restless Arm}
\label{sec:arm}
We model a single heat pump as a discrete-time \gls{mdp}, with state space $\mathcal{X}$, 
binary action space $\mathcal{U}=\{0,1\}$, and reward function $r:\mathcal{X}\times\mathcal{U}\to\R$. 

\subsubsection{Thermal Dynamics}
\label{sec:dynamics}
Each dwelling is a second-order RC model with air and mass nodes
$T_{\mathrm a},T_{\mathrm m}$~($^{\circ}\mathrm{C}$),
\begin{align}
C_{\mathrm a}\,\dot T_{\mathrm a} &= H_{\mathrm m}\big(T_{\mathrm m}-T_{\mathrm a}\big)
  + U_{\mathrm a}\big(T_{\mathrm{amb}}-T_{\mathrm a}\big) + \eta\,P, \label{eq:rc-air}\\
C_{\mathrm m}\,\dot T_{\mathrm m} &= H_{\mathrm m}\big(T_{\mathrm a}-T_{\mathrm m}\big),
  \label{eq:rc-mass}
\end{align}
with capacitances $C_{\mathrm a},C_{\mathrm m}$~(J/K), inter-node/envelope conductances
$H_{\mathrm m},U_{\mathrm a}$~(W/K), ambient $T_{\mathrm{amb}}$, \gls{cop} $\eta$, and
electrical power $P$. Throughout, $P_t$ denotes the mean electrical power over
control step $t$. Per-home RC parameters are calibrated
to identified Dutch dwellings~\cite{leprince2022grey} and drawn from a log-normal fleet
distribution.

\subsubsection{State Space}
\label{sec:state}
We consider a partially observable \gls{mdp}: only the air temperature $T_{\mathrm a}$ is
metered, not the mass node $T_{\mathrm m}$. We normalise $T_{\mathrm a}$ into a \gls{soc}
\begin{equation}
s_t=\tfrac{T_{\mathrm{a},t}-T_{\min}}{T_{\max}-T_{\min}}
\label{eq:soc}
\end{equation}
with $T_{\min}=19,\;T_{\max}=23\,^{\circ}\mathrm{C}$ 
and stack a short lag window of measured signals,
\begin{equation}
\state_t=\big[\,s_{t-4:t},\;T_{\mathrm{amb},t},\;\sin\phi_t,\;\cos\phi_t,\;P_{t-1},\,P_t\,\big]\in\R^{10},
\label{eq:state}
\end{equation}
with $s_{t-4:t}$ the \gls{soc} and its four lags, $\phi_t=2\pi\tau_t/96$ the time-of-day phase
($\tau_t$ the intra-day step), and $(P_{t-1},P_t)$ recent power.
The \gls{soc} window and power lag carry enough history for
the context encoder of Sec.~\ref{sec:learning} to infer the hidden mass dynamics.

\subsubsection{Action Space}
\label{sec:action}
Each step the agent picks a binary action $\action_t\in\{0,1\}$ setting the thermostat
target,
\begin{equation}
T_{\mathrm{sp}}(\action_t)=
\begin{cases}
T_{\min}=19\,^{\circ}\mathrm{C}, & \action_t=0\ \text{(passive)},\\[2pt]
T_{\max}=23\,^{\circ}\mathrm{C}, & \action_t=1\ \text{(active)}.
\end{cases}
\end{equation}
A local thermostat converts this setpoint into electrical power by
weather-compensated proportional feedback,
\begin{equation}
P=
\begin{cases}
\min\!\big(k_{\mathrm p}\,e+\tfrac{U_{\mathrm a}}{\eta}\,(T_{\mathrm{sp}}-T_{\mathrm{amb}})^{+},\;P^{\max}\big), & e>0,\\[2pt]
0, & e\le0,
\end{cases}
\label{eq:thermostat}
\end{equation}
where $e=T_{\mathrm{sp}}(\action_t)-T_{\mathrm a}$ is the setpoint error,
$k_{\mathrm p}$ the thermostat gain, and $P^{\max}$ the unit's rated electrical
power.

\subsubsection{Reward}
\label{sec:reward}
The household pays a flat retail price $\retail$~(\euro/kWh).
The per-step reward is the negative energy cost,
\begin{equation}
r_t=-\,\retail\,P_t\,\Delta t.
\label{eq:reward}
\end{equation}
The cost-minimal single-home policy merely holds the comfort
floor and a home has no private arbitrage; all flexibility is priced only by the
fleet-level activation price.

\subsection{The Coupled Fleet MDP}
\label{sec:coupled}
Stacking the $\Nh$ arms gives a joint \gls{mdp} with state
$\mathbf{x}_t=(\state_{1,t},\dots,\state_{\Nh,t})$ and binary action vector
$\mathbf{a}_t\in\{0,1\}^{\Nh}$. Each home evolves independently. 
However, given the committed plan, the remaining real-time decision is which homes absorb this energy. 
The fleet problem is to ensure $\pstar$ is delivered at the cheapest opportunity cost.
All \glspl{mdp} are thus coupled through a joint constraint: at each step, 
the homes' power draws must sum to the committed day-ahead reference $\pstar_t$,
\begin{equation}
\sum_{i\in\mathcal{N}} P_{i,t}(\action_{i,t}) \approx \pstar_t,
\label{eq:coupling}
\end{equation}
where $P_{i,t}(0)$ and $P_{i,t}(1)$ are home $i$'s passive and active draws.
Delivering the plan at the lowest cost is thus the constrained problem
\begin{equation}
\max_{\{\mathbf a_t\}}\ \E\Big[\textstyle\sum_{t\ge0}\gamma^t\sum_{i\in\mathcal N} r_{i,t}\Big]
\quad\text{s.t.}\quad \eqref{eq:coupling}\ \ \forall t,
\label{eq:fleet-obj}
\end{equation}
with discount $\gamma\in(0,1)$.

This can be defined as an \gls{rmab}. The arms are \emph{restless} because
a home's thermal state drifts under either action. 
The budget \eqref{eq:coupling} is the sole coupling, 
so the per-home subproblems separate once it is
removed. Solving this \gls{rmab} is nonetheless intractable: the joint action
space has $2^{\Nh}$ elements and the budget blocks per-home decomposition (optimal control
of restless bandits is PSPACE-hard in general \cite{papadimitriou1999complexity}).

In summary, the aggregator's problem \eqref{eq:aggregator-problem} splits along
its two timescales. Day-ahead, the plan $\pstar$ and the position $b$ are
committed against forecast prices. In real time, given $\pstar$, delivery is the coupled fleet
problem \eqref{eq:fleet-obj} over the single-home arms, whose only interaction is the budget
\eqref{eq:coupling}. The two different timescales are addressed in the next two sections: 
Sec.~\ref{sec:dayahead} develops the day-ahead aggregation and procurement, 
while Sec.~\ref{sec:whittle} addresses the real-time fleet dispatch.

\section{Day-Ahead Aggregation and Procurement}
\label{sec:dayahead}
The day-ahead layer commits the plan $\pstar$ of \eqref{eq:aggregator-problem} by
minimising procurement cost over the feasible set $\mathcal{F}^{\mathrm{DA}}$. 
Characterising $\mathcal{F}^{\mathrm{DA}}$ exactly is intractable 
\cite{muller2019aggregation,wang2021aggregate,liu2022opf}. 
We treat the fleet as a single virtual thermal store \cite{hao2015aggregate} 
and learn a surrogate from aggregate operating data. 
The surrogate is designed such that it is concave and monotone in the power command.
As a result, the aggregate feasible set it induces is convex (with individual home comfort
enforced locally by each thermostat) and day-ahead procurement reduces to a single \gls{lp}
\cite{lin2025modelfree}.

\subsection{ICNN Surrogate of Aggregate Flexibility}
\label{sec:icnn-model}
The ICNN \cite{amos2017icnn} maps an aggregate power trajectory $(P_t)$ to the fleet's mean \gls{soc}
$(\bar s_t)$, with $\bar s_t=\tfrac1\Nh\sum_i s_{i,t}$ averaging the per-home
\gls{soc} of \eqref{eq:soc}. It is a Hammerstein--modal state-space model with $M$
latent modes,
\begin{align}
e_{m,t}&=\rho_m\,e_{m,t-1}+\beta_m\,\varphi(P_t)+\psi_m(T_{\mathrm{amb},t}),\nonumber\\
\bar s_t&=\textstyle\sum_{m=1}^{M}e_{m,t},
\label{eq:icnn-dyn}
\end{align}
where $e_{m,t}$ is the energy in mode $m$, $\rho_m\in(0,1)$ its retention per step,
$\beta_m\ge0$ its input gain, and $\psi_m$ a small network mapping the exogenous
ambient temperature $T_{\mathrm{amb},t}$ to a per-mode drive. We use $M=2$ modes,
recovering a slow thermal-mass store and a fast air node in parallel to the
two-node dynamics of \eqref{eq:rc-air}--\eqref{eq:rc-mass}. The power enters through a
shared concave, nondecreasing saturation
\begin{equation}
\varphi(P)=h_0\,P+\sum_{k=1}^{K}h_k\,\min(P,c_k),\qquad h_0,h_k\ge0,
\label{eq:icnn-phi}
\end{equation}
a piecewise-linear curve with knots $c_k$ whose diminishing slope captures that with increasing power, 
an increasing fraction of homes reach their maximum temperature and stop absorbing it.

The parameters are identified by minimising the simulation error of $\bar s$
over one-day windows of aggregate operating data $(\bar s_t, P_t, T_{\mathrm{amb},t})$. 
With $M=2$ and $K=4$ knots
spaced over the observed power range, the surrogate reproduces the fleet's mean
\gls{soc} to a \gls{rmse} of $0.043$, or $0.17\,^{\circ}$C.

\subsection{Day-Ahead Procurement LP}
\label{sec:da-lp}
Day-ahead the \gls{vpp}'s goal is to minimise energy (and potentially refund) cost over a one-day horizon $\mathcal T$, 
with the fleet \gls{soc} supplied by the surrogate
\eqref{eq:icnn-dyn}--\eqref{eq:icnn-phi} and comfort imposed as a band on $\bar s_t$,
\begin{equation}
\begin{aligned}
\min_{\pstar,\bar s,\varphi,e}\ &\sum_{t\in\mathcal T}\lambda^{\mathrm{DA}}_t\pstar_t\,\Delta t
 + \lambda^{R_C}\Delta E^+
 \\
\text{s.t.}\ &P_{\min}\le \pstar_t\le P_{\max},\quad s_{\min}\le\bar s_t\le s_{\max},\\
&\varphi_t\le h_0 \pstar_t+\textstyle\sum_k h_k\min(\pstar_t,c_k),\\
&e_{m,t}\le\rho_m e_{m,t-1}+\beta_m\varphi_t+\psi_m(T_{\mathrm{amb},t}),\\
&\bar s_t\le\textstyle\sum_{m} e_{m,t},
\end{aligned}
\label{eq:da-lp}
\end{equation}
for all $t\in\mathcal T$ and modes $m=1,\dots,M$. Here
$\Delta E^+=\max\bigl(0,\sum_{t\in\mathcal T}\pstar_t\Delta t - E_{\min}\bigr)$
is the discretionary energy above the minimum-energy feasible baseline $E_{\min}$,
and $\lambda^{R_C}$ is an ex-ante refund coefficient (quantified in
Sec.~\ref{sec:res-valuestack}) approximating the household-compensation cost
$\widehat C^{R_C}$ of \eqref{eq:aggregator-problem}. The bounds
$[P_{\min},P_{\max}]\subseteq[0,\sum_i P^{\max}_i]$ and
$[s_{\min},s_{\max}]\subseteq[0,1]$ define the aggregate power range and comfort
band. The surrogate enters by its hypograph:
the equality recursion \eqref{eq:icnn-dyn}--\eqref{eq:icnn-phi} is relaxed to the
inequalities above, and both $\Delta E^+$ and each $\min(\pstar_t,c_k)$ are
encoded by standard affine auxiliary variables ($m_{k,t}\le \pstar_t,\ m_{k,t}\le c_k$).
Because $\varphi$ is concave and nondecreasing and
$\rho_m,\beta_m,h_0,h_k\ge0$, every constraint is affine, so \eqref{eq:da-lp} is a
single \gls{lp}, with no binary commitment \cite{lin2025modelfree,chen2020voltage}.

The result is the committed plan $\pstar$, passed to the real-time layer
as the tracking reference of \eqref{eq:coupling}.

Since the deviation of metered consumption from the nominated position settles at the imbalance price
\eqref{eq:aggregator-problem}, the nomination is itself a financial lever. Given a
day-ahead forecast $\hat\pi_t$ of that price, the aggregator hedges the
spread $\hat\pi_t-\lambda^{\mathrm{DA}}_t$ outside a deadband $\varepsilon$,
\begin{equation}
\label{eq:nomination}
b_t=
\begin{cases}
+\rho\,\pstar_t, & \hat\pi_t-\lambda^{\mathrm{DA}}_t>\varepsilon,\\
-\rho\,\pstar_t, & \hat\pi_t-\lambda^{\mathrm{DA}}_t<-\varepsilon,\\
0, & \text{otherwise.}
\end{cases}
\end{equation}
The hedge is sized as a fraction $\rho$ of the committed plan. The nomination $P^{\mathrm{nom}}_t=\pstar_t+b_t$ is clamped to
$[0,\sum_i P^{\max}_i]$ to stay physically coverable. We set
$\rho=0.5$ and $\varepsilon=0.05$~\euro/kWh.


\section{Whittle Index Policy via Lagrangian Decomposition}
\label{sec:whittle}
Problem~\eqref{eq:fleet-obj} has an additively separable objective coupled only by the
power budget, over an exponential joint action space. The Whittle approach makes it
tractable: a relaxation assigns each home a break-even activation cost (its index) and the
fleet is dispatched by ranking those costs.

\subsection{Lagrangian Relaxation}
\label{sec:relaxation}
We dualise the budget in \eqref{eq:fleet-obj}. The balance $\sum_{i}P_{i,t}=\pstar_t$ is one
constraint per step. Following Whittle~\cite{whittle1988restless}, we require it to hold only in
(discounted) time-average rather than at every step, which admits a single Lagrange
multiplier $\price\in\R$~(\euro/kWh) for the whole horizon~\cite{adelman2008relaxations}. At a fixed
$\price$ the relaxed problem decomposes into $\Nh$ independent single-arm \glspl{mdp}, home $i$ maximising
\begin{equation}
\begin{aligned}
&\max_{\mu_i}\ \E\Big[\sum_{t\ge0}\gamma^{t}\,r^{\price}_{i,t}\Big],\\
&r^{\price}_{i,t}=r_{i,t}-\price\,P_{i,t}\,\Delta t\,\action_{i,t},
\end{aligned}
\label{eq:relaxed}
\end{equation}
where $\action_{i,t}\in\{0,1\}$ is the binary action. 
$\price$ is the signed activation price associated with delivering one extra unit of fleet power:
$\price>0$ penalises activation, whereas $\price<0$ rewards it.

\subsection{Indexability and the Whittle Index}
\label{sec:indexability}
Consider a single relaxed arm \eqref{eq:relaxed} and let $Q^{\price}(\state,\action)$ be its optimal
action-value under the activation cost $\price$. Since this cost applies only to the active action, we consider the
active--passive advantage
\begin{equation}
\Delta Q^{\price}(\state)=Q^{\price}(\state,1)-Q^{\price}(\state,0).
\label{eq:advantage}
\end{equation}
The arm is indexable when its passive set
$\{\state:\Delta Q^{\price}(\state)\le0\}$ grows monotonically with $\price$: once $u=0$ is optimal
at a given $\price$, it remains optimal at any higher $\price$~\cite{whittle1988restless}.
Intuitively, indexability means the home responds consistently to the price: as
the activation cost rises, homes only ever drop out of heating, never rejoin,
so ``cheaper than $\price$'' identifies the same homes regardless of where the
cost is set. The Whittle index
$\windex(\state)$ is then the $\price$ at which the arm is indifferent, the unique zero of
\eqref{eq:advantage}: $\Delta Q^{\windex}(\state)=0$. 

It is the marginal activation cost that makes the active and
passive actions equally valuable. 
Under the flat tariff $\retail$, the local thermostat already maintains $T_{\min}$ under $u=0$,
so activating $u=1$ only adds pre-heating cost; hence $\Delta Q^{0}(\state)\le0$
and the break-even cost $\windex(\state)\le0$. The nonnegative flexibility
activation cost used for dispatch is $(-\windex(\state))^{+}$.

\subsection{Merit-Order Dispatch Policy}
\label{sec:dispatch}
The index is a state-dependent opportunity cost. 
It is small for a cold home (low
\gls{soc}) that has room to absorb heat it needs anyway, and large for a home near its
comfort ceiling, where activation mainly adds losses.
At dispatch time, we read each home's index as its bid, $c_i=(-\windex(\state_i))^{+}$~(\euro/kWh). 
The dispatcher switches on the cheapest homes first (homes most able to store cheap heat) until the realised fleet power tracks the committed
reference $\pstar_t$. A \gls{pi} controller on the aggregate
tracking error~\cite{gokhale2023realworld} sets the per-step signed power demand $d_t$,
\begin{equation}
d_t = K_{\mathrm p}\,(\pstar_t-\tilde P_t)\;+\;K_{\mathrm i}\!\!\sum_{\tau\le t}(\pstar_\tau-P^{\mathrm{met}}_\tau)\,\Delta t,
\label{eq:pi}
\end{equation}
whose proportional term acts on the model gap $\pstar_t-\tilde P_t$ ($\tilde P_t$ the predicted
aggregate) and whose anti-windup-clamped integral acts on the realised gap
$\pstar_t-P^{\mathrm{met}}_t$ metered in real time, so persistent power-model bias is dispatched
away rather than tracked open-loop. Homes are activated in increasing $c_i$ until their increments
meet $d_t$. While the \gls{mdp}'s time-step is $\Delta t=15$\,min, 
the \gls{pi} controller runs at $5$\,min intervals to reduce tracking error.

The same merit order also places a deliberate deviation that settles at the imbalance
price. Write $\mathcal{P}(c)=\sum_{i:\,c_i\le c}\big(P_{i,t}(1)-P_{i,t}(0)\big)$ for the
cumulative controllable power increment of all
homes whose cost is at most $c$. Given the fixed day-ahead plan $\pstar_t$ from
\eqref{eq:da-lp}, let $\bar c_t=\min\{c:\mathcal{P}(c)\ge\pstar_t\}$ be the marginal bid
of the last home needed to meet $\pstar_t$. Holding the
nomination at $\pstar_t$, the dispatcher re-clears the curve at a spread-shifted
threshold,
\begin{equation}
\begin{aligned}
c'_t&=\bar c_t+\kappa_s\,(\lambda^{\mathrm{DA}}_t-\tilde\pi_t),\\
\Delta P_t&=\mathcal{P}(c'_t)-\mathcal{P}(\bar c_t),
\end{aligned}
\label{eq:implicit-clear}
\end{equation}
where $\tilde\pi_t$ is the latest published imbalance price and the gain $\kappa_s$ ramps
over the three $5$-min sub-slices $s\in\{0,1,2\}$, $\kappa=(0,\tfrac12,1)$, as the
within-quarter price converges. When imbalance energy is cheap
($\tilde\pi_t<\lambda^{\mathrm{DA}}_t$) the threshold rises above $\bar c_t$ and the
cheapest idle homes pre-heat; when it is expensive the threshold falls and the costliest
active homes are released. Each house's index is its personal activation cost, and the
spread between the day-ahead and imbalance prices is the budget by which the clearing price moves,
activating or releasing exactly those houses the spread makes worth switching. The fleet is steered
to the real-time target
$P^{\mathrm{eff}}_t=\pstar_t+\Delta P_t$, tracked by the \gls{pi} controller of \eqref{eq:pi}
with $\pstar_t$ replaced by $P^{\mathrm{eff}}_t$;
its metered deviation from the nomination settles at $\pi_t$. 

\subsection{Learning the Whittle Index}
\label{sec:learning}
The index is learned using model-free \gls{rl}. The relaxed arm
\eqref{eq:relaxed} is an ordinary single-agent \gls{mdp} whose only $\price$-dependence is
in the reward, so one critic, shared across the \gls{vpp}, represents the entire family of
relaxed problems and exploits their common structure for data
efficiency~\cite{peirelinck2022transfer}. We parametrise it to be affine in the activation cost,
\begin{equation}
Q(\state,\action;\price)=Q_0(\state,\action)-\price\,G(\state,\action),
\label{eq:affine-critic}
\end{equation}
mirroring the relaxed return \eqref{eq:relaxed}, whose value for any fixed policy is a
base return $Q_0$ (at $\price=0$) minus the activation cost times the activation energy $G$ that policy draws. A
single \gls{mlp} maps the standardised lag features of \eqref{eq:state}, a per-home latent
$z$, and a one-hot action to the two heads, with $G=\operatorname{softplus}(\cdot)\ge0$ the
expected discounted activation energy. The latent $z$ comes from a \gls{gru} encoder over
each home's recent on-device history, trained through the critic loss as in PEARL~\cite{rakelly2019efficient}, 
conditioning the shared critic on per-home
characteristics without explicit system identification.

The affine advantage is
$\Delta Q^{\price}(\state)=A_0(\state)-\price\,\Delta G(\state)$, with
$A_0=Q_0(\state,1)-Q_0(\state,0)$ and $\Delta G=G(\state,1)-G(\state,0)$.
With $\Delta G>0$ (lower-clamped numerically), $\Delta Q^{\price}$ decreases in $\price$
with unique closed-form zero
\begin{equation}
\windex(\state)=\frac{A_0(\state)}{\Delta G(\state)}.
\label{eq:affine-index}
\end{equation}

Training is off-policy, and because $\price$ enters only through the
reward, a single replay buffer characterises the whole $\price$-family, with each logged
transition relabelled $r^{\price}=r-\price\,P\,\Delta t\,\action$ at its own sampled activation cost
$\price\sim\mathcal{U}[\price_{\min},\price_{\max}]$ and fitted by $Q$-learning against a
Polyak-averaged target~\cite{riedmiller2005neural,ruelens2017residential,nakhleh2021neurwin}.
In the centralised baseline this buffer pools transitions across homes; because the relaxed
problem decouples by home, the same critic can also be trained in a federated manner, where
each client updates locally on its own buffer and shares only weights~\cite{mcmahan2017fedavg,reddi2021adaptive}.

\section{Experiments and Results}
\label{sec:results}

\subsection{Simulation Setup}
\label{sec:setup}
We evaluate on a fleet of $\Nh=200$ heat pumps. Fleet
heterogeneity is a four-dimensional correlated log-normal distribution over the lumped parameters
$(C_{\mathrm a},C_{\mathrm m},H_{\mathrm m},U_{\mathrm a})$. 
We use real Belgian historical data: ambient temperature and 
wholesale day-ahead and imbalance prices. 
The day-ahead imbalance forecast $\hat\pi_t$ that
drives the nomination is a persistence forecast (the previous day's settled price).
Households face a flat retail tariff $\retail=0.30$\,\euro/kWh.

Training and evaluation are disjoint. The index critic and the aggregate-flexibility
surrogate are learned offline on a held-out winter, then deployed on a separate winter,
with a different fleet sample and different weather and price patterns. 
Each day the committed plan $\pstar$ is set by the procurement
\gls{lp} whose surrogate is re-identified online once per day. 
In real time the fleet tracks $\pstar$ by the Whittle-index merit order policy.

We compare against a passive fleet: each home runs its thermostat at the comfort floor of
$T_{\min}=19\,^{\circ}\mathrm{C}$, with no activation and no aggregator coordination. 
For this baseline, we assume perfect day-ahead commitments, so the aggregator pays only the
day-ahead price for the fleet's consumption and incurs no imbalance cost.

\subsection{Results}
\label{sec:res-fleet}
Over the evaluation winter (2023/2024), and assuming no ex-ante refund penalty ($\lambda^{R_C} = 0$\,\euro/kWh), 
the full value stack cuts total procurement cost by $37.4\%$ (\euro$4068$).
The dispatch layer shifts consumption into the cheapest hours: the fleet buys extra metered energy
$\Delta E$, about $6\%$ more than the passive baseline, but at an $11\%$ lower unit price
(\euro$0.065$ versus \euro$0.073$ per kWh).

\begin{figure}[pos=t]
\centering
\includegraphics[width=\columnwidth]{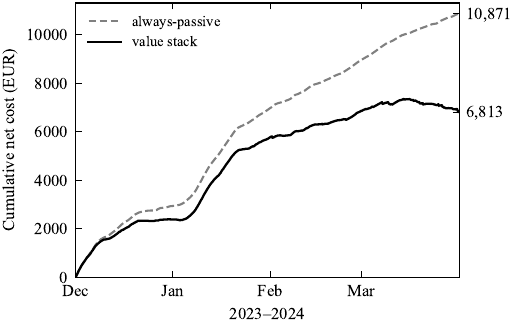}
\caption{Cumulative net market cost over the evaluation winter, against the baseline's day-ahead cost.
The value-stack curve decreases in quarter-hours where the imbalance position earns more than
the day-ahead cost; it ends the season $37.4\%$ below the baseline.}
\label{fig:cumulative-cost}
\end{figure}

The real-time layer tracks the committed plan to a non-deliberate aggregate \gls{rmse} of
$11.2$\,kW (the residual after the deliberate balancing deviations). The settled imbalance energy splits three ways:
$46.2$\,MWh of day-ahead nomination, a purely financial position that leaves physical consumption
unchanged; $12.7$\,MWh of deliberate real-time deviation, a genuine shift in delivered energy; and
$17.1$\,MWh of involuntary tracking error. 
Across the three evaluation winters, this involuntary imbalance amounts to about $11\%$ of the committed energy.
Fig.~\ref{fig:cumulative-cost} shows the
running net market cost for both the baseline and our proposed \gls{vpp} control approach. 
On some days, the imbalance position of the \gls{vpp} creates enough revenue to offset the day-ahead cost,
resulting in a negative net cost. 

\begin{figure*}[pos=t]
\centering
\includegraphics[width=\textwidth]{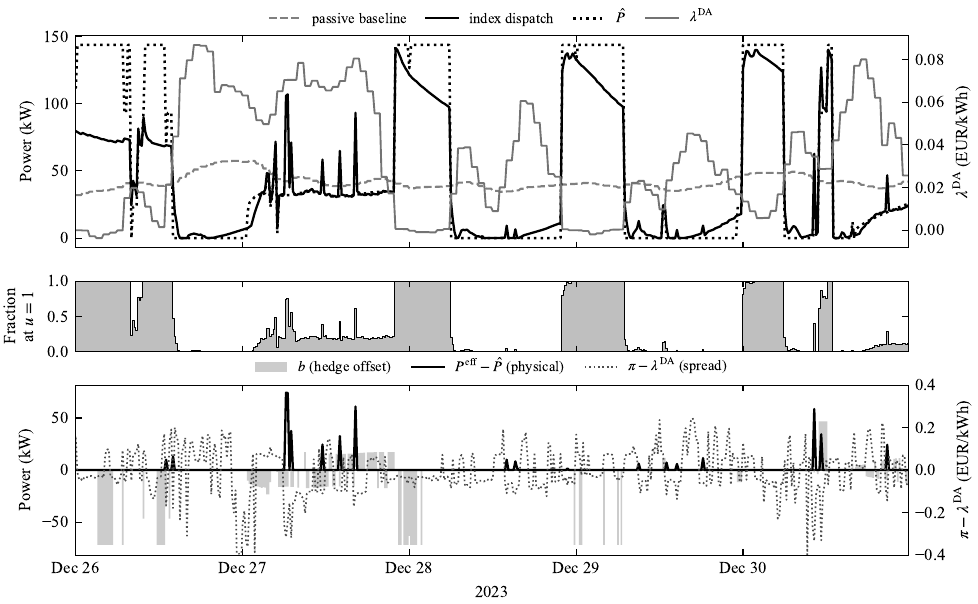}
\caption{Five consecutive winter days. Top: fleet power under index dispatch and under the
passive baseline, $\pstar$, and the day-ahead price $\lambda^{\mathrm{DA}}$ (right axis).
Middle: fraction of homes at $u=1$ ($T_{\max}$). Bottom: the two
imbalance positions, the signed day-ahead hedge offset $b$ around $\pstar$ (with total nomination
$P^{\mathrm{nom}}=\pstar+b\ge0$) and the real-time deviation
$P^{\mathrm{eff}}-\pstar$, with the price spread $\pi-\lambda^{\mathrm{DA}}$ (right axis).}
\label{fig:dispatch-strip}
\end{figure*}

Fig.~\ref{fig:dispatch-strip} shows the system over five consecutive winter days. The top
panel shows the dispatched fleet shifting power into the cheap hours and out of the expensive
ones, tracking the committed reference $\pstar$. The middle panel counts the homes held at
$T_{\max}$. The bottom panel shows the two
imbalance positions, the day-ahead nomination $b$ and the real-time deviation
$P^{\mathrm{eff}}-\pstar$, responding to the imbalance price.
When the \gls{vpp}'s real-time imbalance position has the opposite sign of $\pi - \lambda^{\mathrm{DA}}$, 
it earns revenue from imbalance settlement. 
Similarly, when $\pi - \lambda^{\mathrm{DA}} > 0$ and $b>0$, the \gls{vpp} is effectively 
selling energy at a higher price than it bought it for in the day-ahead market.
Given our conservative implicit balancing approach (with increasing $\kappa_s$ as price updates are published), 
the real-time deviation is used sparingly ($12.7$\,MWh versus $46.2$\,MWh for $b$), yet accounts for $62.0\%$ of net revenue.
The day-ahead nomination hedge $b$ is active more often, 
but with a persistence forecast it captures less value, accounting for $12.5\%$ of net revenue in 2023/2024.

\begin{figure}[pos=t]
\centering
\includegraphics[width=\columnwidth]{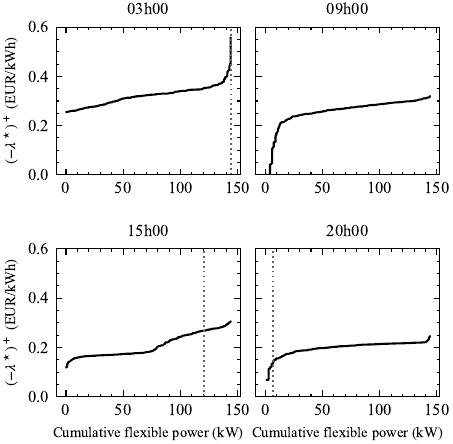}
\caption{Bid ladders at four times of a winter day. 
Each home is a step whose height is its activation cost $(-\windex)^{+}$ and whose width is its nominal power. 
Sorted ascending, the steps form the fleet's flexibility supply curve. 
The dotted vertical line marks where $\pstar + \Delta P$ clears the curve; homes to its left are activated. 
At 15h the plan buys nothing, so no line appears.}
\label{fig:bid-ladders}
\end{figure}

Every 15 minutes the portfolio's merit order is re-evaluated and each house's bid is calculated according to
 \eqref{eq:affine-index}.
Therefore, a bid ladder can be drawn for each quarter-hour, showing the fleet's learned flexibility supply curve.
Fig.~\ref{fig:bid-ladders} makes the merit order concrete. Each home is a
cost--quantity step: its activation cost $(-\windex)^{+}$ over a width equal to its
nominal power, sorted in ascending order. 
A \gls{pi} controller tracking $\pstar + \Delta P$ sets the power to buy each step, 
and the merit order clears up to it at the dotted line, activating
the homes to its left. The clearing shifts with the regime: at the cheap night (03h)
it takes almost the whole fleet to pre-store heat, whereas in the afternoon (15h) it buys
nothing. 

\begin{figure}[pos=t]
\centering
\includegraphics[width=\columnwidth]{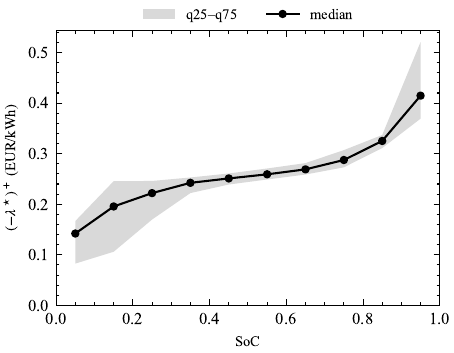}
\caption{Activation price $(-\windex)^{+}$ against \gls{soc} at a fixed hour (03h), as median and
$q_{25}$--$q_{75}$ band over the winter and all homes. The index rises with \gls{soc}: homes with
thermal room bid low, homes near their comfort ceiling bid high.}
\label{fig:index-soc}
\end{figure}

The learned index is explainable. In Fig.~\ref{fig:index-soc} we bin each home's activation cost $(-\windex)^{+}$ 
by its \gls{soc}. Because it also varies with time of day, we condition on an
example fixed hour (03h). The figure shows the price rises with increasing \gls{soc}, so a home with thermal room
bids low and one near its comfort ceiling bids high. The learned bids
thus reflect the physical opportunity cost of activation.

\subsection{Centralised vs.\ Federated Training}
\label{sec:res-federated}
To improve privacy of \gls{vpp} participants, the index-conditioned critic can be
trained in a federated manner: each home updates the critic on its own transitions and shares
only model weights, never raw consumption data. Table~\ref{tab:kpis} summarises results and
compares the federated fleet against centralised training over the same winter. 
Federated training recovers most of the saving at near-identical tracking: \euro$3756$ ($34.5\%$)
against the centralised \euro$4068$ ($37.4\%$), at $11.26$ against $11.17$\,kW tracking \gls{rmse}.
The shortfall is concentrated in the real-time balancing lever, whose value is the most sensitive to
the quality of the learned index.

\begin{table}[pos=t]
\centering
\caption{Portfolio-level comparison of centralised vs.\ federated training over the evaluation winter (200 homes). Override fraction: share of home--time steps in which the dispatcher activates a home ($u=1$).}
\label{tab:kpis}
\begin{tabular}{lrr}
\toprule
Metric & Centralised & Federated \\
\midrule
Full saving (\euro) & 4,068 & 3,756 \\
\quad relative (\%) & 37.4 & 34.5 \\
Tracking RMSE (kW) & 11.17 & 11.26 \\
Tracking imbalance (MWh) & 17.1 & 17.5 \\
Override fraction & 0.212 & 0.221 \\
\bottomrule
\end{tabular}

\end{table}

\subsection{Compensation \& Analysis}
\label{sec:res-valuestack}
In the previous sections we looked at the problem purely from the aggregator/supplier perspective,
and assumed $\lambda^{R_C}=0$\,\euro/kWh.
One way to unlock household flexibility is to refund participating homes for the extra energy cost
they incur from \gls{vpp} operation.
While the energy component may be set by the supplier, households also pay taxes and grid fees (about
\sfrac{2}{3} of the retail rate in Belgium).
The exact refund scheme depends on the \gls{brp}'s business model; for simplicity, we compare each
household's cost under the \gls{vpp} to its baseline cost and refund any positive difference ex post.
Separately, $\lambda^{R_C}$ in \eqref{eq:da-lp} is an ex-ante \gls{lp} penalty: setting
$\lambda^{R_C}=0$ omits compensation from day-ahead planning (while still incurring ex-post refunds),
whereas $\lambda^{R_C}=0.2$\,\euro/kWh proxies the grid-fee and tax rate day ahead.

Table~\ref{tab:valuestack} breaks the portfolio-level result down by value stream, evaluation winter,
and $\lambda^{R_C}$. The full saving splits into day-ahead load shaping at $\lambda^{\mathrm{DA}}$, the
net nomination hedge $b$ (earning the spread $\pi-\lambda^{\mathrm{DA}}$), and the real-time
balancing deviation $\Delta P$ (settled at the imbalance price $\pi$), less the cost of involuntary imbalance. In 2023/2024, 
the two imbalance streams together contribute the
majority of the saving, with the physical real-time deviation dominating the financial nomination
hedge. Increasing $\lambda^{R_C}$ from $0$ to $0.2$ deters low-spread thermal banking whose
ex-post refund would exceed its wholesale gain:
the full saving falls from \euro$4068$ to \euro$3365$, but compensation falls faster (from \euro$1719$ to
\euro$801$), so the aggregator net margin rises from \euro$2349$ to \euro$2564$ and real-time tracking
tightens (\gls{rmse} $11.2$ to $6.8$\,kW).

The amount of wholesale arbitrage the aggregator can do is limited by the 
day-ahead price spread and the refund coefficient $\lambda^{R_C}$.
Table~\ref{tab:valuestack} shows the evaluation winters span a wide range of price
conditions, with intraday day-ahead spreads from $0.06$ to $0.18$\,\euro/kWh. 
In the high-spread winters of 2021/2022 and 2022/2023, day-ahead load shaping alone already
exceeds the household compensation (\euro$5133$ against \euro$1549$ in 2021/2022), so the aggregator is
profitable before taking any imbalance position.

Real-time balancing revenue is governed by the lower tail of the imbalance price, not by its
dispersion. The median of $\pi$ falls by more than half across the three winters and its standard
deviation barely moves, yet the $\Delta P$ revenue rises, from \euro$1707$ in 2021/2022 to \euro$2524$
in 2023/2024. The mechanism is asymmetric: a long system drives $\pi$ negative and the fleet is paid to pre-heat. 
The 2023/2024 winter, despite the smallest spread, prices below zero in $35\%$ of quarter-hours and
reaches a fifth percentile of $-0.23$\,\euro/kWh, against $11\%$ and $-0.07$\,\euro/kWh in 2021/2022.

The day-ahead nomination hedge $b$ is a purely financial position and is net-positive in every winter
(\euro$878$, $986$, and $509$), settling the spread $\pi-\lambda^{\mathrm{DA}}$ symmetrically in either
direction. Without altering physical consumption, it can also profit when the system is short
($\pi>\lambda^{\mathrm{DA}}$), where physical curtailment is limited by the need to re-heat later,
complementing $\Delta P$ across price regimes. Its
realised value is bounded by forecast quality: a persistence predictor captures only $8$ to $14\%$ of
the perfect-foresight ceiling (\euro$6.1$ to $7.8$k per winter). 

\begin{table*}[pos=t]
\centering
\caption{Portfolio-level value-stack breakdown (200 homes) over three evaluation winters, by day-ahead
refund coefficient $\lambda^{R_C}$.}
\label{tab:valuestack}
\small
\begin{tabular}{lrrrrrr}
\toprule
 & \multicolumn{2}{c}{2021/2022} & \multicolumn{2}{c}{2022/2023} & \multicolumn{2}{c}{2023/2024} \\
\cmidrule(lr){2-3}\cmidrule(lr){4-5}\cmidrule(lr){6-7}
$\lambda^{R_C}$ (\euro/kWh) & 0 & 0.2 & 0 & 0.2 & 0 & 0.2 \\
\midrule
\multicolumn{7}{@{}l}{\textit{Cost reduction vs.\ passive (\euro)}}\\
Full saving & 6138 & 4904 & 4193 & 3247 & 4068 & 3365 \\
\quad DA load shaping ($\lambda^{\mathrm{DA}}$) & 5133 & 3638 & 3304 & 1876 & 1670 & 634 \\
\quad DA nomination hedge ($b$, net) & 878 & 1077 & 986 & 1029 & 509 & 621 \\
\quad RT balancing ($\Delta P$) & 1707 & 1975 & 2107 & 2397 & 2524 & 2700 \\
\quad Involuntary imbalance & -1580 & -1786 & -2205 & -2055 & -635 & -591 \\
\addlinespace
\multicolumn{7}{@{}l}{\textit{Compensation and margin (\euro)}}\\
Household refund (ex post) & 1549 & 953 & 1359 & 818 & 1719 & 801 \\
Net margin & 4589 & 3952 & 2834 & 2429 & 2349 & 2564 \\
\addlinespace
\multicolumn{7}{@{}l}{\textit{Imbalance energy (MWh)}}\\
DA nomination ($b$) & 48.2 & 52.1 & 49.8 & 53.3 & 46.2 & 51.3 \\
RT balancing ($\Delta P$) & 18.6 & 19.8 & 13.9 & 16.3 & 12.7 & 13.9 \\
Involuntary imbalance & 15.4 & 13.7 & 16.5 & 12.0 & 17.1 & 10.6 \\
\addlinespace
\multicolumn{7}{@{}l}{\textit{Operation}}\\
Tracking RMSE, $P^{\mathrm{met}}{-}P^{\mathrm{eff}}$ (kW) & 9.6 & 9.1 & 11.0 & 8.7 & 11.2 & 6.8 \\
Unit cost (\euro/kWh) & 0.206 & 0.218 & 0.170 & 0.181 & 0.065 & 0.073 \\
\addlinespace
\multicolumn{7}{@{}l}{\textit{Price environment}}\\
Intraday day-ahead price spread (\euro/kWh) & \multicolumn{2}{c}{0.18} & \multicolumn{2}{c}{0.12} & \multicolumn{2}{c}{0.06} \\
Imbalance price median (\euro/kWh) & \multicolumn{2}{c}{0.21} & \multicolumn{2}{c}{0.16} & \multicolumn{2}{c}{0.09} \\
Imbalance price $\sigma$ (\euro/kWh) & \multicolumn{2}{c}{0.18} & \multicolumn{2}{c}{0.19} & \multicolumn{2}{c}{0.15} \\
Imbalance price ${<}0$ (\% of QH) & \multicolumn{2}{c}{11} & \multicolumn{2}{c}{18} & \multicolumn{2}{c}{35} \\
Imbalance price 5th percentile (\euro/kWh) & \multicolumn{2}{c}{-0.07} & \multicolumn{2}{c}{-0.09} & \multicolumn{2}{c}{-0.23} \\
\bottomrule
\end{tabular}

\end{table*}

\section{Conclusion and Future Work}
\label{sec:conclusion}
Operating a heat-pump fleet on wholesale markets requires committing a day-ahead plan without a
tractable model of the fleet's flexibility, and delivering it in real time over $2^{\Nh}$ joint
actions. Prior learned dispatchers rank homes on the cost of deviation, which is not a price
comparable to the market's, and, to our knowledge, a learned Whittle index has not been used to
dispatch a heat-pump fleet against a market commitment.
We therefore presented a method to operate a residential heat-pump fleet as a \gls{vpp} across two
timescales. Day-ahead, a model-free \gls{icnn} surrogate of the fleet's aggregate flexibility
reduces procurement to a single \gls{lp} that commits a cost-optimal plan $\pstar$. In real
time, delivering $\pstar$ is cast as an \gls{rmab}. A Lagrangian relaxation prices the fleet
coupling with a single activation price, and its break-even value is the Whittle index. An
affine critic $Q_0-\price G$ learns this index in closed form, and a merit-order dispatcher
consumes it. We evaluated the method on a 200-home fleet over three winters. On top of day-ahead load shaping, 
two imbalance-market levers stack additively: a real-time
implicit-balancing deviation that re-clears the same Whittle merit order at a price shifted by the
imbalance spread, and a purely financial day-ahead nomination that leaves physical consumption untouched. 
Across the three considered winters, together with day-ahead load shaping, they cut total procurement cost (wholesale plus imbalance) by
between $14\%$ and $37\%$. Real-time balancing carries most of the value when day-ahead spreads are small 
and the imbalance price is frequently negative, whereas day-ahead load shaping
dominates in the high-price, high-spread winters, with the forecast-driven nomination adding a
thinner, higher-variance margin throughout. 

Both learned components are trained offline on a held-out winter. The \gls{icnn} surrogate is
identified from aggregate operating data alone and is re-identified online once per day during
deployment; it reproduces the fleet's mean \gls{soc} to an \gls{rmse} of $0.043$, or $0.17\,^{\circ}$C
(Sec.~\ref{sec:icnn-model}). The Whittle index is learned with a latent state that 
encodes each home's characteristics. 
The approach relies solely on operational data and requires no per-home thermal model. 

This study does not isolate the contribution of the \gls{icnn}. The plans it commits are delivered
to a non-deliberate tracking \gls{rmse} of $11.2$\,kW (Sec.~\ref{sec:res-fleet}), but this residual
combines surrogate error with real-time dispatch error, and the surrogate was not compared against
simpler aggregate models such as a linear virtual battery.
Moreover, because comfort is imposed only on the mean \gls{soc} predicted by a learned surrogate, the
plan $\pstar$ carries no guarantee that every home can deliver it within its comfort band.
Future work will therefore quantify the surrogate's accuracy out of sample and its effect on
procurement cost against such alternatives, and explore a more structured surrogate that guarantees
feasibility and allows local constraints to be taken into account.
Furthermore, while the current Whittle index policy works well for heat pumps with binary actions,
it does not directly handle multi-action or continuous-action arms;
extending it to richer action spaces is a natural next step.
Finally, the day-ahead nomination hedge $b$ was net-positive in every winter, but, driven by a
persistence forecast of the imbalance price, it captured only $8$ to $14\%$ of its perfect-foresight
value (Sec.~\ref{sec:res-valuestack}). Future work will explore more accurate imbalance price
forecasting models.

\bibliographystyle{elsarticle-num}
\bibliography{references}

\end{document}